\documentclass[journal]{IEEEtran}

\usepackage{amsmath}
\usepackage{tabularx}
 
\usepackage{amssymb}
\usepackage{cite}
\usepackage[dvipsnames]{xcolor}
\usepackage{graphicx}
\graphicspath{{./figures/}}

\usepackage{amsmath}
\usepackage{amsfonts}
\usepackage{siunitx}
\usepackage{booktabs}
\usepackage{multirow}
\usepackage{diagbox}
\usepackage{threeparttable}
\usepackage{makecell}

\usepackage{algorithm}
\usepackage{algpseudocode}

\usepackage{float}
\usepackage{verbatim}
\usepackage{listings}

\makeatletter

\newcommand{\Rmnum}[1]{\expandafter\@slowromancap\romannumeral #1@}
\makeatother

\definecolor{codegray}{gray}{0.95}
\definecolor{deepblue}{rgb}{0,0,0.5}
\definecolor{deepgreen}{rgb}{0,0.5,0}
\definecolor{deepred}{rgb}{0.6,0,0}

\lstdefinestyle{mypython}{
  language=Python,
  backgroundcolor=\color{codegray},
  basicstyle=\ttfamily\small,
  keywordstyle=\color{deepblue}\bfseries,
  commentstyle=\color{deepgreen},
  stringstyle=\color{deepred},
  breaklines=true,
  frame=tb,
  showstringspaces=false,
  xleftmargin=1em,
  escapeinside={(*@}{@*)}
}

\usepackage[
  colorlinks=true,
  linkcolor=blue,
  citecolor=blue,
  urlcolor=blue
]{hyperref}

\usepackage{eso-pic}
\AddToShipoutPictureBG*{%
  \AtPageUpperLeft{%
    \raisebox{-0.26in}{\makebox[\paperwidth][c]{\parbox{0.92\paperwidth}{\centering\scriptsize
      This work has been submitted to the IEEE for possible publication. Copyright may be transferred without notice, after which this version may no longer be accessible.}}}}}
\begin{document}

\title{HD-ViT with ChainCIM: Co-Designing Neuro-Symbolic Vision Models and RRAM--eDRAM Compute-in-Memory}

\author{Mufeng~Chen, Luqi~Zheng, and Haitong~Li%
\thanks{This work was supported in part by the U.S. National Science Foundation (NSF) under CAREER Award No.~2543547, and in part by the NSF under Award No.~2425498, with industry partners as specified in the Future of Semiconductors (FuSe2) program. \textit{(Corresponding author: Haitong Li)}}%
\thanks{The authors are with the Elmore Family School of Electrical and Computer Engineering, Purdue University, West Lafayette, IN 47907, USA (e-mail: haitongli@purdue.edu).}} %

\markboth{}%
{Chen \MakeLowercase{\textit{et al.}}: HD-ViT with ChainCIM}

\maketitle

\begin{abstract}
We present HD-ViT and ChainCIM, a neuro-symbolic vision model and a fused RRAM--eDRAM compute-in-memory (CIM) architecture that are co-designed for few-shot edge learning and inference. From the algorithm perspective, HD-ViT couples a pretrained vision transformer with a hierarchical holographic reduced representation (HRR) side memory, which binds features from several backbone depths and aggregates the resulting support representations into one prototype per class. Under a controlled comparison on CIFAR-100, CUB-200, and Omniglot, it improves session-averaged accuracy over both final-layer linear and HRR heads across all 15 backbone--dataset settings. Tighter neural--symbolic coupling and compression via DFT/iDFT binding, Kronecker-factorized weights, and vector-quantized (VQ) attention expose short matrix chains with reusable intermediates. From the hardware perspective, ChainCIM executes these matrix chains inside a fused RRAM--eDRAM macro via charge sharing, keeping intermediates \textit{in situ} to eliminate inter-stage data movement and repeated quantization. Simulated in a 40-nm process, the co-design reduces the energy of the adapted transformer blocks and HRR side memory by 16.4$\times$ relative to the uncompressed model on eDRAM-CIM. Our approach further generalizes to circulant, VQ-attention, and Kronecker-decomposed networks with 7.1$\times$ to 25.5$\times$ energy reduction, where fused execution alone contributes up to 2.09$\times$.
\end{abstract}


\section{Introduction}

Modern edge vision systems increasingly require on-device adaptation and learning from few examples (e.g., personalization, domain adaptation, and class-incremental updates) under strict hardware resource constraints~\cite{tao2020fewshotclassincrementallearning}. Vision transformers (ViTs) have become strong, scalable backbones for recognition and dense prediction~\cite{vaswani2023attentionneed,dosovitskiy2021imageworth16x16words}. However, compared with CNNs~\cite{he2015deepresiduallearningimage}, their weak inductive priors and the cost of self-attention translate into high data demand and large compute and memory overheads, which makes few-shot, on-device scenarios particularly challenging. Meanwhile, neuro-symbolic (NeSy) approaches combine neural feature learning with symbolic structure and have been applied to perception, control, and few-shot learning~\cite{10.1371/journal.pcbi.1012426, yang2025neurosymbolicartificialintelligenceimproving, hallyburton2025assuredautonomyneurosymbolicperception, yeung2024selfattentionbasedsemanticdecomposition, luo2024endtoendneurosymbolicreinforcementlearning, hersche2023neurovectorsymbolic, wan2025cogsysefficientscalableneurosymbolic}. In particular, hyperdimensional (HD) computing and vector symbolic architectures (VSAs) provide a symbolic substrate for such models: they represent symbols with high-dimensional distributed vectors and support binding, superposition, and associative recall~\cite{Kleyko_2022, Kleyko_2023}. These operations are well matched to low-data and few-shot settings.

However, deploying NeSy models at the edge faces two key challenges. First, existing NeSy--VSA designs often either append a symbolic module only at the model output or replace a core neural component with its symbolic counterpart. Such coarse-grained integration leaves the interaction between neural and symbolic representations largely underexplored, which limits the expressiveness of NeSy models under tight edge resource constraints. Second, the high-dimensional vectors in the symbolic component introduce significant computation and memory overheads. Prior work has mostly optimized the neural and symbolic components in isolation through alternative data representations~\cite{10.1145/3695053.3731031}, early termination~\cite{10.1145/3669940.3707254}, and compression~\cite{wan2025cogsysefficientscalableneurosymbolic}, whereas joint optimization and co-compression across the full NeSy model remain largely unaddressed. Moreover, on conventional accelerators, the heterogeneous compute kernels, intermediate representations, and conversions introduced by NeSy integration incur substantial data-movement and quantization overheads~\cite{9382915, 9867947}, which may offset the efficiency benefits of the model itself. Prior in-memory HD computing accelerators~\cite{7838428,8480107,10061603,10546635} target only the symbolic operations and do not address the kernels at the neural--symbolic boundary.

\begin{figure}[t]
\centering
\includegraphics[width=.85\columnwidth]{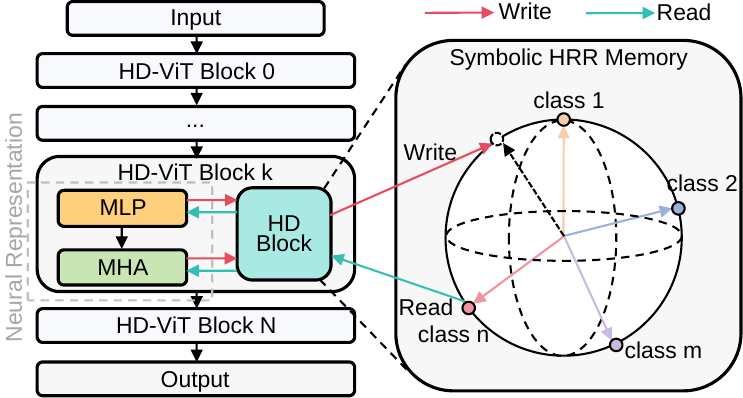}
\caption{Overview of HD-ViT, where a pretrained vision backbone is coupled with a hierarchical hyperdimensional side memory that stores prototypes for few-shot class-incremental learning.}
\label{Intro}
\end{figure}

\begin{figure*}[!t]
\centering
\includegraphics[width=\textwidth]{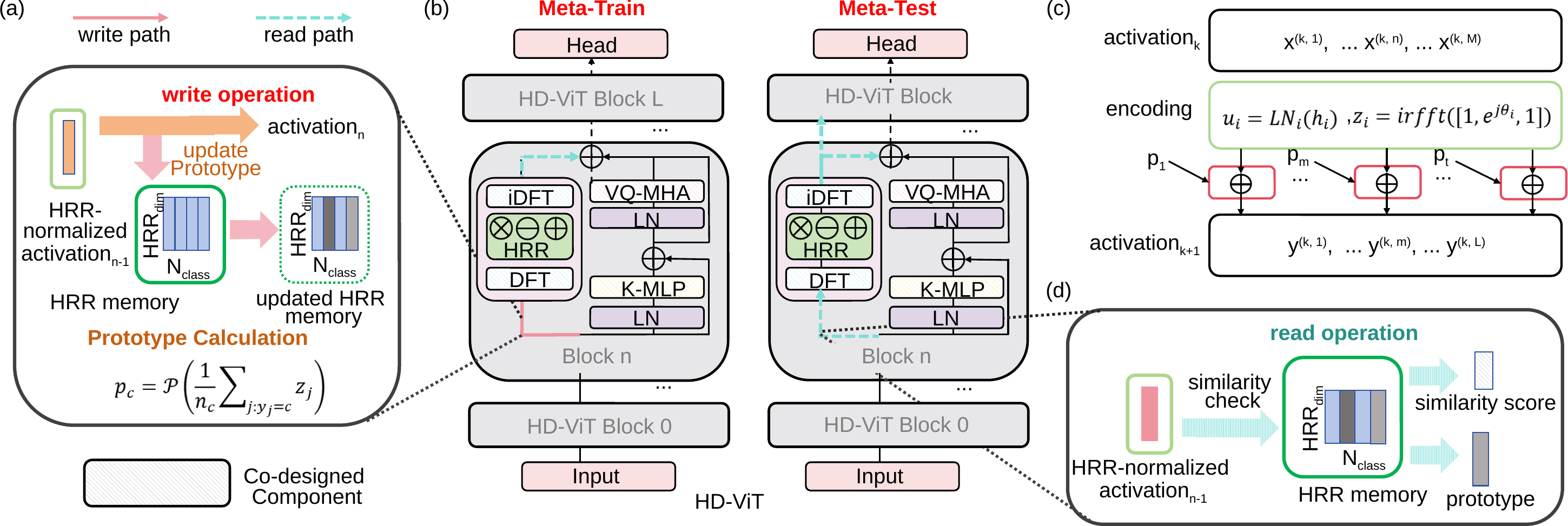}
\caption{Architecture of HD-ViT and its hierarchical HRR side memory. (a) Class-prototype construction and memory update from support representations. (b) Base-session Meta-training and meta-testing flows. Here, VQ-MHA denotes vector-quantized multi-head attention, and K-MLP denotes Kronecker-decomposed MLP. (c) Hierarchical HRR representation construction from normalized backbone activations. (d) Associative readout by similarity matching between the query representation and stored class prototypes.}
\label{HD-ViT model}
\end{figure*}

Our key observation is that these two challenges are connected. Coupling symbolic memory more tightly with the backbone to address the first challenge introduces new kernels at every coupling point. Specifically, these kernels include the DFT/iDFT operations of holographic reduced representation (HRR) binding, as well as Kronecker-factorized weights and vector-quantized attention once the model is compressed for edge deployment. Although these kernels stem from different sources, they share a similar structure. Each is a short chain of two or three matrix operations, where the output of one stage is immediately consumed by the next. On a conventional accelerator or a compute-in-memory (CIM) design built around isolated matrix--vector multiplication, intermediates in such matrix chains must be read out, quantized, and written back for the next stage. Therefore, the data-movement and conversion overheads in the second challenge are not incidental, but follow directly from how these chains are executed.

This observation suggests that the model and hardware should be co-designed around matrix-chain execution rather than optimized in isolation. From the algorithm perspective, we propose HD-ViT, a hyperdimensional vision transformer that couples a pretrained backbone with a hierarchical HRR side memory. Instead of attaching symbolic memory only to the final layer, HD-ViT binds features tapped from several backbone depths and aggregates the support
representations into one HRR prototype per class to address the first challenge, as shown in \autoref{Intro}. We then reformulate the ViT backbone and HRR operations into matrix-chain primitives through Kronecker factorization, vector-quantized attention, and Fourier-domain HRR. We further compress these components jointly rather than in isolation, so that the compressed model explicitly exposes the resulting chains. From the hardware perspective, we develop ChainCIM, a fused RRAM--eDRAM CIM architecture that executes matrix-chain computations \textit{in situ}. Specifically, the stationary operand is held in multilevel RRAM, the intermediate is passed to gain-cell eDRAM through charge sharing, with the next stage computed in place. Together, the matrix-chain reformulation and the ChainCIM architecture address the second challenge.

The main contributions of this work are summarized as follows. (1) We propose HD-ViT, a hyperdimensional vision transformer that binds features across multiple backbone depths into unitary HRR class prototypes for few-shot class-incremental learning, and systematically evaluate Per-Tap, Shared, and XAttn-Per-Tap neural--symbolic coupling strategies. Under a controlled comparison on CIFAR-100, CUB-200, and Omniglot, this hierarchical HRR side memory improves session-averaged accuracy (AvgAcc) over final-layer linear and HRR heads in all 15 evaluated backbone--dataset settings. (2) We introduce a matrix-chain reformulation and validation-guided joint compression of HD-ViT that unifies Fourier-domain HRR binding, structured Kronecker factorization, and vector-quantized attention into short matrix chains. Applied with mixed INT4/INT8 precision to the upper four transformer blocks, HRR side memory, and class readout, this co-compression reduces compute by 54--62\% and storage by 20--31\% over the adapted scope. (3) We develop ChainCIM, a fused RRAM--eDRAM analog CIM architecture supporting direct and transposable matrix-chain execution. ChainCIM combines DC-current-free charge-sharing transfer and a shared single-slope time-domain sensing path to keep intermediates \textit{in situ} without inter-array data movement or repeated conversion. On HD-ViT, this co-design reduces energy by 16.4$\times$ over the compressed scope (5.4$\times$ from joint compression, 1.9$\times$ from RRAM--eDRAM operand mapping, and 1.6$\times$ from fused execution) relative to the uncompressed model on eDRAM-CIM design. Even against a separate RRAM--eDRAM CIM baseline, the co-design lowers the end-to-end energy of HD-ViT by 22.94\%, and fused execution alone provides $1.2\times$ to $2.09\times$ savings on circulant and Kronecker-decomposed networks.

The rest of the paper is organized as follows. \autoref{sec:hd-vit} presents HD-ViT, its hierarchical HRR side memory, and the matrix-chain reformulation and joint compression techniques. \autoref{sec:hd-former} describes ChainCIM, covering the execution model and fused RRAM--eDRAM CIM design. \autoref{sec:system-eval} evaluates HD-ViT on ChainCIM and extends the analysis to representative workloads. \autoref{sec:conclusion} concludes the paper.

\vfill %

\section{HD-ViT: Hyperdimensional Vision Transformer}
\label{sec:hd-vit}

\subsection{HRR-Memory augmented ViT for few-shot learning}
\begin{table}[t]
\centering
\caption{FSCIL benchmark protocols.}
\label{tab:datasets}
\scriptsize
\renewcommand{\arraystretch}{1.05}
\begin{tabular*}{\columnwidth}{@{\extracolsep{\fill}}lrrrl@{}}
\toprule
Dataset & Classes & Base & Total Sessions & Increment \\
\midrule
CIFAR-100 & 100 & 60 & 9 & 5-way 5-shot \\
CUB-200 & 200 & 100 & 11 & 10-way 5-shot \\
Omniglot & 1623 & 1200 & 10 & 47-way 5-shot \\
\bottomrule
\end{tabular*}
\end{table}\begin{table}[t]
 \centering
 \caption{Controlled comparison of hierarchical HRR side-memory placement and final-layer-only heads with a frozen post-tap backbone and without prototype-count correction. Each entry reports $H_T$/AvgAcc (\%).}
 \label{tab:side_vs_head}
 \scriptsize
 \setlength{\tabcolsep}{7.5pt}
 \renewcommand{\arraystretch}{1.05}
 \begin{tabular}{llccc}
 \toprule
 Dataset & Backbone & \makecell{HRR Side\\(Ctrl.)} & Linear Head & HRR Head \\
 \midrule
 \multirow{5}{*}{CIFAR-100}
 & DeiT-T   & 51.61 / \textbf{66.55} & 55.31 / 61.05 & 55.99 / 64.15 \\
 & DeiT-S   & 59.34 / \textbf{72.36} & 61.52 / 67.15 & 62.27 / 69.98 \\
 & DeiT-B   & 61.67 / \textbf{74.91} & 60.15 / 64.88 & 64.80 / 71.94 \\
 & Swin-T   & 49.26 / \textbf{68.79} & 57.10 / 65.47 & 58.25 / 67.53 \\
 & ConvNeXt-B & 62.34 / \textbf{74.45} & 54.99 / 62.10 & 57.79 / 67.58 \\
 \midrule
 \multirow{5}{*}{CUB-200}
 & DeiT-T   & 54.40 / \textbf{64.16} & 46.22 / 52.72 & 46.36 / 52.65 \\
 & DeiT-S   & 53.36 / \textbf{65.38} & 45.46 / 52.77 & 51.78 / 59.81 \\
 & DeiT-B   & 54.05 / \textbf{66.66} & 38.86 / 46.00 & 53.24 / 61.74 \\
 & Swin-T   & 48.83 / \textbf{62.42} & 50.16 / 57.69 & 48.21 / 55.48 \\
 & ConvNeXt-B & 49.26 / \textbf{63.01} & 33.91 / 42.74 & 32.64 / 40.67 \\
 \midrule
 \multirow{5}{*}{Omniglot}
 & DeiT-T   & 58.00 / \textbf{62.06} & 0.00 / 6.46 & 0.22 / 9.00 \\
 & DeiT-S   & 61.65 / \textbf{64.58} & 0.06 / 10.48 & 4.21 / 13.40 \\
 & DeiT-B   & 67.33 / \textbf{69.85} & 0.00 / 12.29 & 0.06 / 10.32 \\
 & Swin-T   & 62.44 / \textbf{65.38} & 0.28 / 10.00 & 2.92 / 12.30 \\
 & ConvNeXt-B & 65.35 / \textbf{68.68} & 0.00 / 11.50 & 1.18 / 11.89 \\
 \bottomrule
 \end{tabular}
 \end{table}

\begin{table}[t]
 \centering
 \caption{Comparison of the Per-Tap, Shared, and XAttn-Per-Tap coupling strategies in $H_T$/AvgAcc (\%), under the dataset-specific evaluation recipe with prototype-count correction.}
 \label{tab:arch_ablation_full}
 \scriptsize
 \setlength{\tabcolsep}{6pt}
 \renewcommand{\arraystretch}{1.05}
 \begin{tabular}{llccc}
 \toprule
 Dataset & Backbone & Per-Tap & Shared & XAttn-Per-Tap \\
 \midrule
 \multirow{5}{*}{CIFAR-100}
 & DeiT-T   & 59.97 / \textbf{67.15} & 59.04 / 65.87 & 56.30 / 63.11 \\
 & DeiT-S   & 65.74 / \textbf{73.11} & 65.00 / 72.45 & 60.95 / 67.75 \\
 & DeiT-B   & 68.28 / \textbf{75.73} & 68.06 / 75.43 & 50.73 / 59.20 \\
 & Swin-T   & 54.80 / 61.47 & 56.19 / \textbf{69.48} & 56.54 / 66.92 \\
 & ConvNeXt-B & 67.17 / \textbf{74.72} & 66.88 / 74.42 & 66.90 / 74.08 \\
 \midrule
 \multirow{5}{*}{CUB-200}
 & DeiT-T   & 56.50 / 63.77 & 57.66 / \textbf{64.47} & 57.21 / 64.17 \\
 & DeiT-S   & 55.25 / 65.15 & 56.19 / \textbf{65.43} & 55.76 / 65.15 \\
 & DeiT-B   & 58.27 / 68.09 & 58.52 / 67.72 & 59.94 / \textbf{68.41} \\
 & Swin-T   & 51.34 / \textbf{63.78} & 50.49 / 62.63 & 52.69 / 62.44 \\
 & ConvNeXt-B & 51.32 / \textbf{62.94} & 50.46 / 62.82 & 51.24 / 60.86 \\
 \midrule
 \multirow{5}{*}{Omniglot}
 & DeiT-T   & 56.94 / \textbf{61.25} & 55.13 / 59.11 & 37.79 / 38.53 \\
 & DeiT-S   & 62.52 / \textbf{65.45} & 60.40 / 63.22 & 61.78 / 63.98 \\
 & DeiT-B   & 65.99 / 68.79 & 66.50 / \textbf{69.07} & 66.21 / 68.57 \\
 & Swin-T   & 61.67 / \textbf{65.13} & 60.59 / 63.66 & 53.16 / 52.73 \\
 & ConvNeXt-B & 65.78 / \textbf{69.24} & 63.01 / 66.73 & 40.70 / 43.27 \\
 \bottomrule
 \end{tabular}
 \end{table}

HD-ViT couples a pretrained vision backbone with a hierarchical HRR side memory, as shown in \autoref{HD-ViT model}. Rather than attaching symbolic memory only to the final backbone representation, HD-ViT taps features from several depths in the top region of the backbone. Each tap is encoded into a unitary HRR code, and these codes are bound into a single side representation from which class prototypes are formed. Features at different depths carry complementary information, and binding composes them into one prototype for similarity-based class scoring. At inference, a query is scored by two branches: the HRR branch compares the bound side representation with the stored prototypes (\autoref{HD-ViT model}(a) and (d)), while a reference branch performs nearest-class-mean matching on the final backbone feature. The two scores are corrected for class sample count and then blended. Below, we first define the learning setting and the HRR primitives, and then describe each component of the model.

We consider the standard few-shot class-incremental learning (FSCIL) setting~\cite{tao2020fewshotclassincrementallearning}, where a model is first trained on a data-rich base session and then adapts incrementally to novel classes using only a few labeled samples per class. Samples from previous sessions remain unavailable during later adaptation, whereas evaluation covers all classes observed so far. As illustrated in \autoref{HD-ViT model}(b), HD-ViT learns the hierarchical HRR representation from base-session data during meta-training. During meta-testing, the learned representation is used to construct and update class prototypes from few-shot support samples, while query samples are classified through associative memory readout. We evaluate HD-ViT on three representative FSCIL benchmarks: CIFAR-100 for generic object recognition, CUB-200 for fine-grained visual classification, and Omniglot for large-class few-shot character recognition. The benchmark protocols are summarized in Table~\ref{tab:datasets}. Let $a_t$ denote the top-1 accuracy after session $t$, and let $a_T^{\mathrm{old}}$ and $a_T^{\mathrm{new}}$ denote the final-session accuracies on base and incremental classes, respectively. We report \begin{align} \mathrm{AvgAcc} &= \frac{1}{T+1}\sum_{t=0}^{T}a_t,\\
H_T &= \frac{ 2a_T^{\mathrm{old}}a_T^{\mathrm{new}}}{a_T^{\mathrm{old}}+a_T^{\mathrm{new}}}.
\end{align}
Here, AvgAcc measures performance throughout the incremental sequence, whereas $H_T$ reflects the balance between old- and new-class performance at the final session. Following Plate's HRR formulation~\cite{377968}, circular-convolution binding and its implemented approximate inverse for HRR vectors $a,b\in\mathbb{R}^{D}$ are given by
\begin{align}
 a\circledast b
  &=\mathcal{F}^{-1}\!\left(\mathcal{F}(a)\odot\mathcal{F}(b)\right),\\
 a^{\dagger}[d]&=a[-d\bmod D],\\
 \operatorname{unbind}(q,a)&=q\circledast a^{\dagger}.
\end{align}
For a unitary vector $a$, $|\mathcal{F}(a)|=1$, so $a^{\dagger}$ is its exact inverse. Therefore, HRR introduces DFT/iDFT operations, element-wise multiplication, and high-dimensional prototype storage in addition to conventional ViT computation. These operators are reformulated into matrix-chain primitives in \autoref{sec:matrix-compression}.

The hierarchical side representation is built from five tapped features, denoted in order by $\mathbf h_0,\ldots,\mathbf h_4$. For a 12-block DeiT backbone, these taps consist of the representation entering Block~8 and the outputs of Blocks~8--11, with $\mathbf h_i$ denoting the corresponding CLS-token representation. For Swin and ConvNeXt, the tapped features are spatially
mean-pooled. In the default Per-Tap configuration, the side branch reads these tapped representations without modifying the backbone feature stream. Each tapped feature is first normalized by layer normalization (LN) as:
\begin{equation}
\mathbf u_i=\operatorname{LN}_i(\mathbf h_i).
\end{equation}
An independent phase encoder then maps $\mathbf u_i$ to a unitary HRR code:
\begin{align}
\boldsymbol\theta_i &= \pi\tanh\!\left[ W_i^{(2)} \operatorname{GELU} \!\left( W_i^{(1)}\mathbf u_i+\mathbf b_i^{(1)}
\right) +\mathbf b_i^{(2)} \right],\\
\mathbf z_i &= \operatorname{irfft} \!\left( [1,e^{j\boldsymbol\theta_i},1] \right).
\end{align}
where GELU denotes the Gaussian error linear unit. These five HRR codes are combined through circular-convolution binding:
\begin{equation}
\mathbf z_{\mathrm{side}} = \mathbf z_0\circledast \mathbf z_1\circledast\cdots\circledast \mathbf z_4.
\label{eq:side-binding}
\end{equation}
For a support sample s with class label $y_s=c$ and side-representation $\mathbf z_{side,s}$, the class prototype is constructed as
\begin{equation}
\mathbf p_c = \mathcal P\!\left( \frac{1}{n_c} \sum_{s:y_s=c}\mathbf z_{side,s} \right),
\label{eq:prototype}
\end{equation}
where
\begin{equation}
\mathcal P(\mathbf v) = \mathcal F^{-1}\!\left( \frac{\mathcal F(\mathbf v)} {|\mathcal F(\mathbf v)|} \right)
\end{equation}
projects the class means back onto the unitary HRR manifold. The default memory thus stores one $D$-dimensional prototype per class. The score also uses an auxiliary mean and a final
feature mean. For scoring, HD-ViT combines two complementary class-score branches. Within the HRR branch, a low-dimensional auxiliary branch preserves the magnitude information discarded by phase-only encoding by computing $\mathbf m_i=W_{\mathrm{aux},i}\mathbf u_i+\mathbf b_{\mathrm{aux},i}$ for each tap. These five auxiliary features are accumulated as $\mathbf m^{\mathrm{hrr}}=\sum_{i=0}^{4}\mathbf m_i$, and $\bar{\mathbf m}_c^{\mathrm{hrr}}$ denotes the corresponding class mean. The HRR branch then compares the hierarchical side representation with both the stored HRR prototype and its auxiliary magnitude reference:
\begin{equation}
s_c^{\mathrm{hrr}}(\mathbf x) = \beta_{\mathrm{hrr}} \left[ \cos\!\left( \mathbf z_{\mathrm{side}}, \mathbf p_c
\right) + \gamma \cos\!\left( \mathbf m^{\mathrm{hrr}}, \bar{\mathbf m}^{\mathrm{hrr}}_c \right) \right].
\label{eq:hrr-score-main}
\end{equation}

In parallel, the reference feature branch uses the final visual representation $\mathbf z_s^{\mathrm{pre}}=\mathbf h_{4,s}$ to perform nearest-class-mean matching:
\begin{align}
\boldsymbol\mu_c^{\mathrm{pre}} &= \frac{1}{n_c} \sum_{s=1}^{n_c} \mathbf z_{c,s}^{\mathrm{pre}},\\ s_c^{\mathrm{pre}}(\mathbf x) &= \beta_{\mathrm{pre}} \cos\!\left( \mathbf h_4, \boldsymbol\mu_c^{\mathrm{pre}} \right).
\end{align}
Here $\beta_{\mathrm{pre}}$ is a fixed hyperparameter, while $\beta_{\mathrm{pre}}$ and $\gamma$ are learnable parameters. Because base and incremental classes are represented by different numbers of samples, their prototype-based scores exhibit a systematic calibration difference. Therefore, we apply count correction independently to the two score branches:
\begin{equation}
\widetilde s_c^{\,b} = q_c^{\,b}s_c^{\,b}, \qquad b\in\{\mathrm{hrr},\mathrm{pre}\}.
\end{equation}
Here, $q_c^{\,b}$ is a sample-count-dependent correction factor estimated from within-class feature statistics. Specifically, let $\bar{\mathbf z}_c^{\,b}$ denote the sample mean of the branch-$b$ representation of class $c$, and let $\widehat v_c^{\,b}=\frac{1}{n_c^{\,b}}\sum_s\|\mathbf z_{c,s}^{\,b}\|_2^2-\|\bar{\mathbf z}_c^{\,b}\|_2^2$ denote its within-class variance estimate. A branch-specific coefficient is estimated over the data-rich classes, and the correction factor increases as the sample count decreases:
\begin{equation}
\widehat k^{\,b} = \operatorname*{median}_{c:\,n_c^{\,b}\ge 10} \frac{\widehat v_c^{\,b}}{\|\bar{\mathbf z}_c^{\,b}\|_2^2}, \qquad q_c^{\,b} = \sqrt{1+\frac{\widehat k^{\,b}}{n_c^{\,b}}}.
\end{equation}
The final class score is then given by
\begin{equation}
s_c = (1-\lambda)\widetilde s_c^{\,\mathrm{hrr}} + \lambda\widetilde s_c^{\,\mathrm{pre}}.
\label{eq:blend-main}
\end{equation}
We use $\lambda=0.9$ for CIFAR-100 and CUB-200, and $\lambda=0.5$ for Omniglot. To compare the hierarchical HRR side memory with final-layer-only heads under a controlled backbone setting, the evaluation in Table~\ref{tab:side_vs_head} freezes all post-tap backbone blocks and disables prototype-count correction. This is because count correction does not directly apply to the trained base-class weights or the fixed class symbols used by the final-layer linear and HRR heads. Meanwhile, all three configurations retain the same frozen final-layer nearest-class-mean (NCM) reference branch, with a blend weight of 0.9 for CIFAR-100 and CUB-200 and 0.5 for Omniglot. Accordingly, the HRR Side result in Table~\ref{tab:side_vs_head} serves as a controlled head-placement baseline rather than the full Per-Tap configuration evaluated in Table~\ref{tab:arch_ablation_full}.

As shown in Table~\ref{tab:side_vs_head}, the hierarchical HRR side configuration achieves higher AvgAcc than both final-layer-only baselines across all 15 backbone--dataset settings under this controlled evaluation. Meanwhile, the final-session harmonic mean $H_T$ shows a more mixed trend, which indicates that the AvgAcc advantage does not uniformly translate into a better balance between old and new classes at the final session.

\begin{figure}[t]
\centering
\includegraphics[width=1\columnwidth]{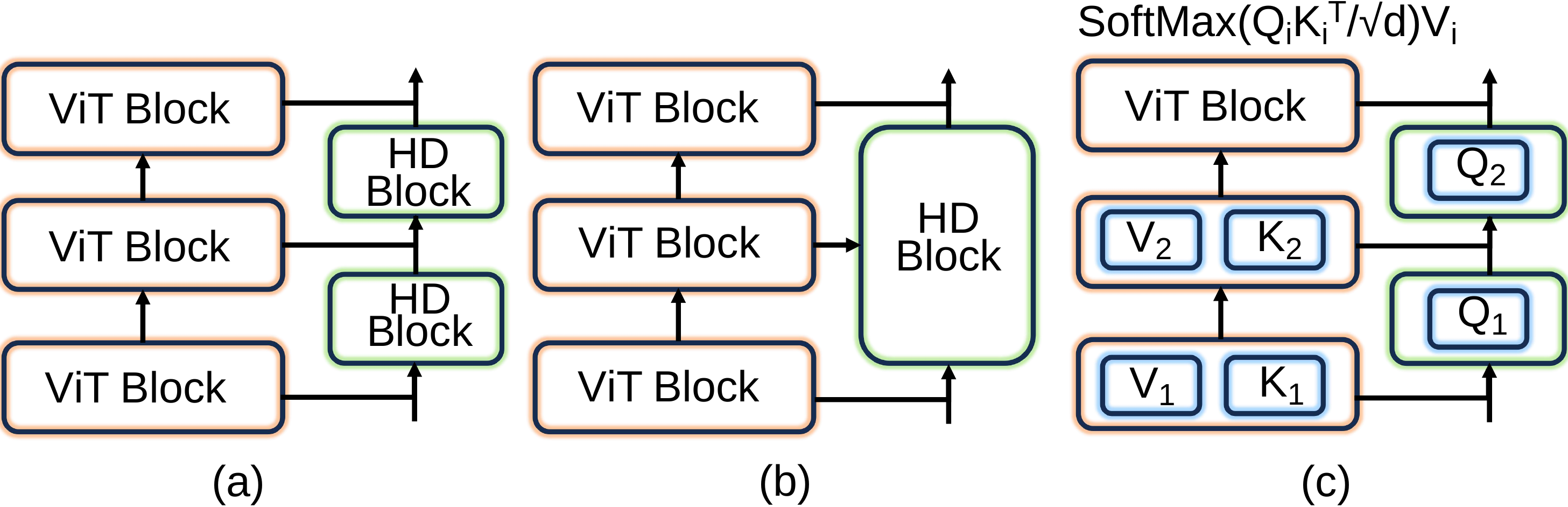}
\caption{Architectural ablations of the neural--symbolic coupling in HD-ViT. (a) \emph{Per-Tap} (default): an independent phase encoder at each tap. (b) \emph{Shared}: one phase encoder shared across taps; (c) \emph{XAttn-Per-Tap}: separate taps, with the memory additionally fed back into the post-tap blocks through cross-attention.}
\label{arch ablation vit}
\end{figure}

We next evaluate the three neural--symbolic coupling strategies shown in \autoref{arch ablation vit} under the dataset-specific evaluation recipe, with prototype-count correction enabled for all three configurations. Specifically, the post-tap backbone remains frozen for CIFAR-100 and is fine-tuned for CUB-200 and Omniglot. In this comparison, \emph{Per-Tap} assigns an independent phase encoder to each tapped backbone representation, whereas \emph{Shared} reuses the same encoder across taps. Finally, \emph{XAttn-Per-Tap} retains separate tapped representations, while additionally feeding the memory representation back into the post-tap backbone through cross-attention before each post-tap block. %

As shown in Table~\ref{tab:arch_ablation_full}, \emph{Per-Tap} achieves higher AvgAcc than \emph{Shared} in 11 of the 15 evaluated settings, and exceeds \emph{XAttn-Per-Tap} in 11 settings with one additional tie. In terms of the final-session harmonic mean $H_T$, \emph{Per-Tap} outperforms \emph{Shared} in 10 settings and \emph{XAttn-Per-Tap} in 9 settings. Meanwhile, \emph{Shared} reuses the phase encoder across the five taps, reducing the side-branch parameter count from 1.82M to 0.36M (an 80.2\% reduction) while its $H_T$ remains within 3 percentage points of \emph{Per-Tap} across all evaluated settings. In contrast, \emph{XAttn-Per-Tap} performs competitively on CUB-200, but exhibits larger variation across backbones and datasets. Swin-T on CIFAR-100 is the one setting where \emph{Shared} shows a clear advantage. Therefore, we use \emph{Per-Tap} as the default HD-ViT configuration and retain \emph{Shared} and \emph{XAttn-Per-Tap} as architectural ablations.

\begin{figure}[t]
\centering
\includegraphics[width=1\columnwidth]{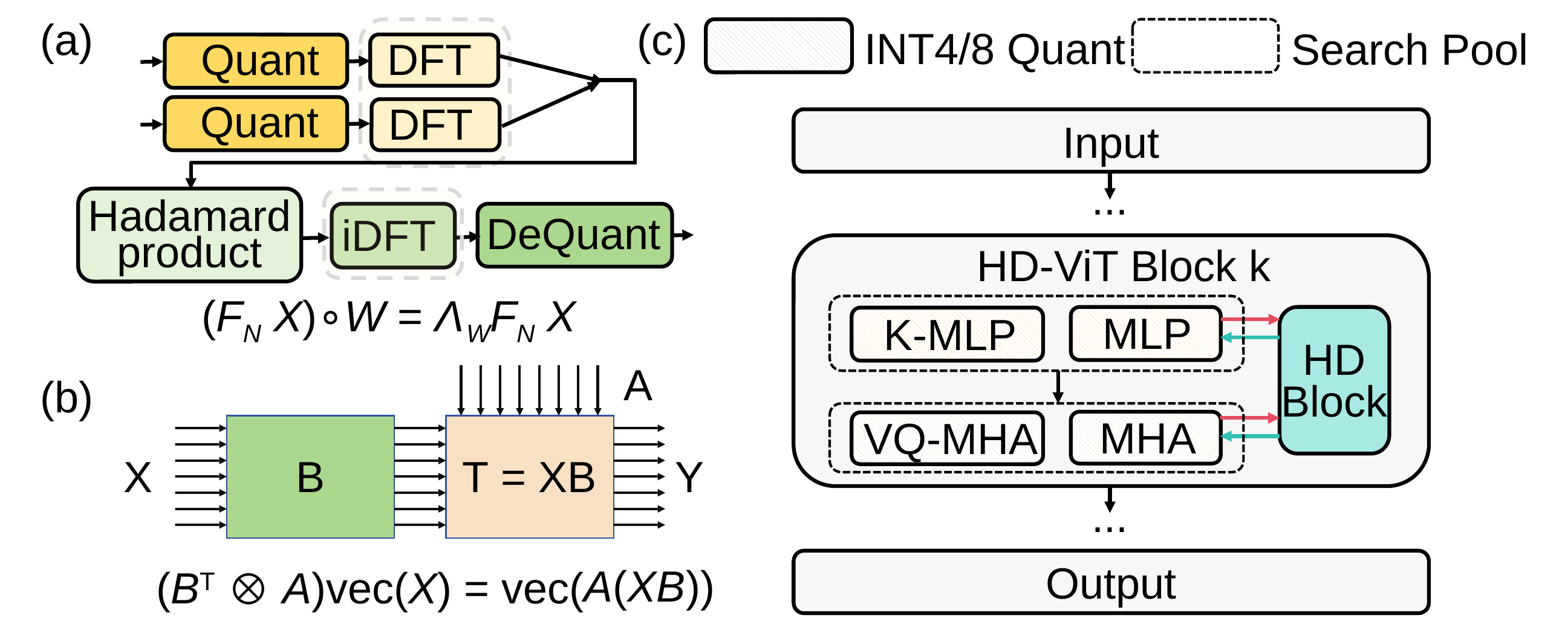}
\caption{Hardware-oriented operator rewrites and joint compression search. (a) Quantized DFT/iDFT implementation of Fourier-domain HRR operations. (b) Kronecker-factorized matrix multiplication layer evaluated as two matrix products with an intermediate. (c) Joint search space over Kronecker factorization, vector-quantized attention, and mixed precision.}
\label{nas}
\end{figure}
\begin{figure}[t]
\centering
\includegraphics[width=.9\columnwidth]{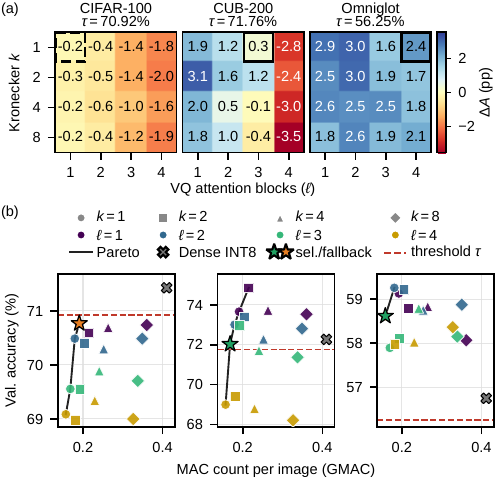}
\caption{Mixed INT4/INT8 joint compression results. (a) Validation-accuracy margin $\Delta A$ across Kronecker terms $k$ and VQ-attention blocks $\ell$. (b) Accuracy--compute trade-offs over the compressed scope. Solid boxes and stars indicate selected configurations, and the dashed box denotes the fallback.}
\label{nas saving}
\end{figure}

\begin{figure*}[!t]
\noindent
\begin{minipage}[t]{0.49\textwidth}
\textbf{(a) Direct computation without reuse}\\[-0.5mm]
\begin{lstlisting}[
style=mypython,
basicstyle=\ttfamily\scriptsize,
aboveskip=1pt,
belowskip=0pt,
lineskip=-1pt,
xleftmargin=0.5em
]
Input:
    A[M][K], B[K][N], C[N][P]

Output:
    Y[M][P]
Initialize Y to 0
for i = 0 to M-1:
    for l = 0 to P-1:
        sum = 0
        for j = 0 to N-1:
            for k = 0 to K-1:
                sum += A[i][k] * B[k][j] * C[j][l]
        Y[i][l] = sum
return Y
\end{lstlisting}
\end{minipage}
\hfill
\begin{minipage}[t]{0.49\textwidth}
\textbf{(b) Tiled computation with reuse}\\[-0.5mm]
\begin{lstlisting}[
style=mypython,
basicstyle=\ttfamily\scriptsize,
aboveskip=1pt,
belowskip=0pt,
lineskip=-1pt,
xleftmargin=0.5em
]
Input:
    A[M][K], B[K][N], C[N][P]
    tile size = BS
Output:
    Y[M][P]
Initialize Y to 0
for ii = 0 to M-1 step BS:
    for jj = 0 to N-1 step BS:
        T = 0
        for kk = 0 to K-1 step BS:
            T += A[ii, kk] * B[kk, jj]
        for ll = 0 to P-1 step BS:
            Y[ii, ll] += T * C[jj, ll]
return Y
\end{lstlisting}
\end{minipage}
\vspace{-1mm}
\caption{Matrix-chain computation $Y=ABC$. (a) Direct computation without intermediate reuse. (b) Tiled computation with intermediate reuse, adopted by all evaluated CIM architectures.}
\label{pseudo code}
\end{figure*}
\begin{figure*}[!t]
\centering
\includegraphics[width=2\columnwidth]{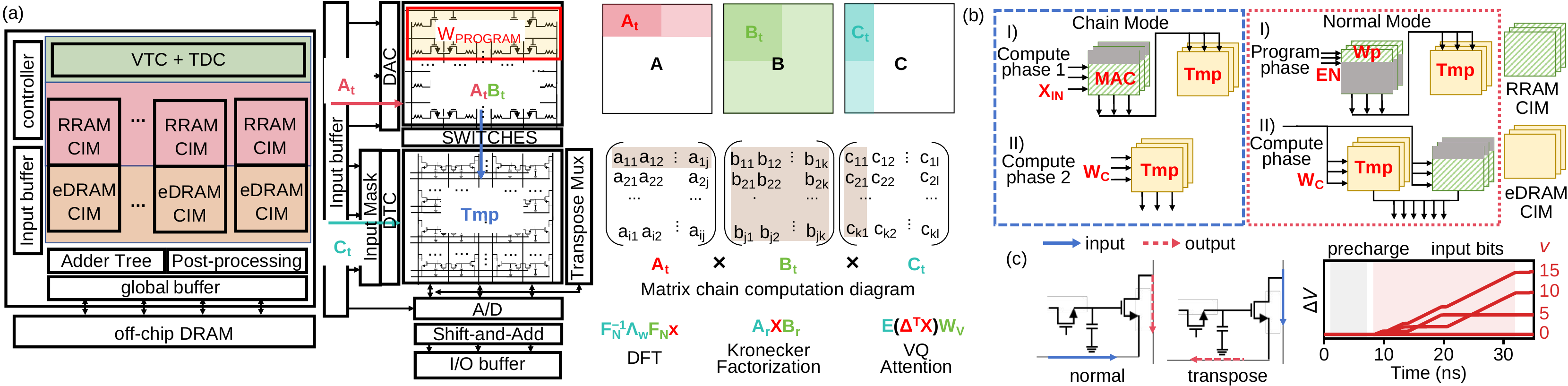}
\caption{Overview of ChainCIM. (a) Fused RRAM--eDRAM CIM macro organization and the mapping of the three operator rewrites onto the chain $A_t\times B_t\times C_t$. (b) Two-phase chain mode, in which the intermediate is computed in RRAM and transferred to eDRAM, and normal mode, in which the eDRAM array is programmed by RRAM and used as a conventional CIM array. (c) Normal and transposed input/output paths of the eDRAM cell, with simulated transposed readout waveforms. $\Delta V$ denotes the readout voltage relative to the reference, and $v$ denotes a 4-bit input code.}
\label{hdformer overview}
\end{figure*}
\subsection{Compressing HD-ViT with Matrix Decomposition}
\label{sec:matrix-compression}
The hierarchical side memory and the adapted top blocks add computation and storage on top of the backbone. Therefore, we jointly compress HD-ViT over the scope adapted in the previous subsection: Blocks~8--11 (with blocks indexed from zero), the side-memory modules, and the class-memory readout. Meanwhile, the patch embedding and Blocks~0--7 remain unchanged. Since the HRR dimension $D$ sets both the representational capacity and the prototype-storage cost, we keep $D$ fixed and instead optimize the matrix operators and numerical precision. This search is hardware-agnostic: configurations are compared by validation accuracy and multiply-accumulate (MAC) count over the compressed scope, where the MAC count serves as a proxy for the execution cost on ChainCIM.

The search space in \autoref{nas} covers three operator rewrites, each converting an operator into a short matrix chain. First, as shown in \autoref{nas}(a), Fourier-domain HRR operations are expressed as quantized DFT/iDFT with Hadamard products in between. Since the Hadamard product with a fixed vector $\mathbf w$ equals multiplication by the diagonal matrix $\Lambda_{\mathbf w}$ (i.e., $(F_N\mathbf x)\circ\mathbf w = \Lambda_{\mathbf w}F_N\mathbf x$), a bind-and-read operation forms the chain $F_N^{-1}\Lambda_{\mathbf w}F_N\mathbf x$, where the N-point DFT matrix $F_N$ serves as a fixed operand, and the frequency-domain vector is the intermediate. In hardware evaluation, the 1024-point DFT/iDFT is decomposed into radix stages (8, 8, 8, 2), with twiddle factors folded into the stage matrices. Two consecutive radix-8 stages are fused in chain mode, while the remaining stages use conventional GEMM. Second, large matrices in the neural backbone and HRR-related transformations are factorized using structured Kronecker factorization~\cite{tahaei2021kroneckerbertlearningkroneckerdecomposition,
edalati-etal-2022-kronecker}:
\begin{equation}
\widehat{W} = \sum_{r=1}^{k} B_r^{\mathsf T} \otimes A_r,
\label{eq:kron}
\end{equation}
where $k$ denotes the number of retained Kronecker terms. The factor shapes are chosen from exact divisors of the input and output dimensions closest to a square split, and the factors are initialized from a rank-$k$ SVD of the rearranged weight matrix. As shown in \autoref{nas}(b), each term is evaluated as $(B_r^{\mathsf T}\otimes A_r)\operatorname{vec}(X)=\operatorname{vec}(A_r(XB_r))$ (i.e., two smaller matrix products with the intermediate $XB_r$ in between), which replaces a full operator and reduces parameter storage. Last, in selected transformer blocks, vector-quantized (VQ) attention~\cite{lingle2024transformervqlineartimetransformersvector} approximates the key matrix as $K\approx\Delta \Gamma$, where $\Gamma$ is the codebook and $\Delta$ is the one-hot assignment matrix. Since each key is assigned to a single codeword, $\exp(Q\Gamma^T\Delta^T)=E\Delta^T$, where $E=\exp(Q\Gamma^T)$ with the query scaling absorbed into $Q$. The attention output is thus $E(\Delta^TV)$ normalized row-wise by $E(\Delta^T\mathbf{1})$. For CIM execution, we further rewrite the value aggregation as $\Delta^TV=(\Delta^TX)W_V$, reducing the number of value projections from the token count to the codebook size. Each head uses 32 codewords fitted by k-means on keys from 256 base-session training images and held fixed during fine-tuning. \autoref{nas}(c) shows the resulting search space: in each of the four adapted blocks, the MLP may be Kronecker-factorized, the attention may be vector-quantized, and the quantized operators may use INT4 or INT8. Collectively, these rewrites expose short matrix chains with intermediate tensors, matching the execution pattern targeted by ChainCIM.

We guide configuration selection by comparing each mixed-precision configuration against the INT8 full model validation baseline, defining the accuracy threshold as
$\tau=A_{\mathrm{val}}^{\mathrm{Full,INT8}}-0.5$
and accuracy margin as
\begin{equation}
    \Delta A=A_{\mathrm{val}}^{\mathrm{config}}-\tau,
\end{equation}
where accuracy is measured in percentage points. Hence, $\Delta A\geq0$ indicates that the configuration satisfies the 0.5-percentage-point validation criterion. Among the configurations with $\Delta A\geq0$, we select the one with the fewest MACs over the compressed scope, breaking ties first by storage and then by validation accuracy. If no configuration satisfies the criterion, we fall back to the most accurate configuration whose MAC count does not exceed that of the INT8 full model baseline. For accounting, compute includes the MAC operations in Blocks~8--11, the side-memory modules, and class-memory scoring, while excluding DFT/iDFT, HRR binding, normalization, and scalar operations. Similarly, storage includes packed model weights, inference-time class-prototype memory, and constant matrices, while excluding activations and temporary update statistics.

\autoref{nas saving}(a) shows $\Delta A$ across the number of retained Kronecker terms $k$ and the number of VQ attention blocks $\ell$ in the mixed INT4/INT8 setting. Two trends are observed. First, the margin is only weakly affected by $k$: within a column, $\Delta A$ changes by at most 1.3 percentage points from $k=1$ to $k=8$ on CIFAR-100, CUB-200, and Omniglot. Second, the sensitivity to $\ell$ varies across
datasets: increasing $\ell$ from 1 to 4 causes accuracy losses of less than one percentage point on Omniglot but up to 5.5 percentage points on CUB-200. As a result, $k=1$ is selected across all three datasets, with $\ell=3$ for CUB-200 and $\ell=4$ for Omniglot. On CIFAR-100, no configuration satisfies the criterion, so the fallback selects $\ell=1$. \autoref{nas saving}(b) places these choices on the accuracy--compute plane: across the selected configurations, compute is reduced by 54--62\% and storage is reduced by 20--31\% over the compressed scope. When the unchanged patch embedding and Blocks~0--7 are also included, these choices yield end-to-end reductions of 17--20\% in compute and 5.6--6.2\% in storage. The matrix chains exposed by these compression strategies constitute the target workloads for ChainCIM in the following sections.

\section{ChainCIM Architecture}
\label{sec:hd-former}

ChainCIM is the hardware side of the co-design. It executes the matrix chains produced by the rewrites in \autoref{sec:matrix-compression} on a fused RRAM--eDRAM CIM macro, where the intermediate of one matrix operation is passed to the next without leaving the macro. In this section, we first describe the execution model required by such chains (\autoref{sec:chain-model}), and then present the fused macro and its operating modes (\autoref{sec:macro}). Finally, we discuss the circuit design, including the RRAM-assisted eDRAM programming path, the shared time-domain sensing circuit, and the layout and design parameters (\autoref{sec:circuit}).

\subsection{Matrix-Chain Execution Model}
\label{sec:chain-model}

Matrix-chain execution differs from isolated general matrix multiplication (GEMM) because the intermediate generated by one operator immediately becomes the input to the next. Consider $A\in\mathbb{R}^{m\times n}$, $B\in\mathbb{R}^{n\times l}$, $C\in\mathbb{R}^{l\times p}$, and the matrix chain $Y=ABC$ in \autoref{pseudo code}. If the three factors are evaluated without retaining the intermediate product, as in \autoref{pseudo code}(a), the computation cost is $\mathcal{O}(mnlp)$. In contrast, if the intermediate $AB$ is stored and reused, as in the tiled flow of \autoref{pseudo code}(b), the cost drops to $\mathcal{O}(mnl+mlp)$. Here, all evaluated designs reuse the intermediate. With separate RRAM and eDRAM arrays, this involves readout, quantization, buffering, and a write into the second array. Fused execution passes the intermediate by charge sharing.

All three rewrites in \autoref{sec:matrix-compression} produce matrix chains of this form, as illustrated in \autoref{hdformer overview}(a). Specifically, Fourier-domain HRR operations apply a diagonal weighting between a forward and an inverse transform. Kronecker-factorized layers evaluate $A_rXB_r$ (i.e., two matrix products with the intermediate $XB_r$ in between). The numerator of VQ attention forms the chain $E((\Delta^T X)W_V)$. From the hardware perspective, general matrix-chain computation may involve different dataflow patterns, depending on the operand layout and mapping of each matrix operation. To accommodate these patterns, ChainCIM supports both direct and transposed access to intermediate results, extending its applicability to a broader range of matrix-chain workloads. Specifically, ChainCIM provides two chain modes, as described in \autoref{sec:macro}: (1) the chain mode for direct intermediate transfer, and (2) the transposable chain mode for computation with transposed intermediate access.

\subsection{Fused RRAM--eDRAM Macro and Operating Modes}
\label{sec:macro}
\begin{figure}[t]
\centering
\includegraphics[width=.95\columnwidth]{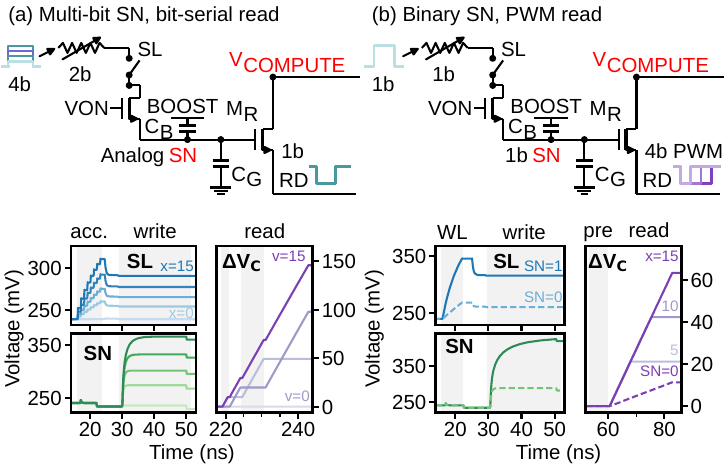}
\caption{Fused RRAM--eDRAM cell configurations and simulated waveforms. $x$, $v$ denote 4-bit input codes. (a) Multi-bit accumulation with an analog SN and 4-bit bit-serial readout. (b) Binary intermediate with a 1-bit SN and 4-bit PWM readout.}
\label{kernel}
\end{figure}

\begin{figure}[t]
\centering
\includegraphics[width=.9\columnwidth]{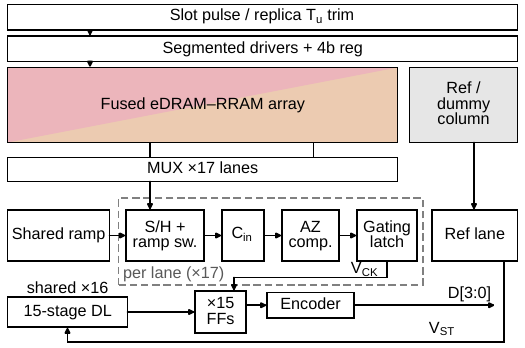}
\caption{Block diagram of the shared time-domain readout circuits for the RRAM and eDRAM arrays, with segmented eDRAM input drivers and a reference-triggered TDC.}
\label{td sense}
\end{figure}

\begin{figure}[t]
\centering
\includegraphics[width=\columnwidth]{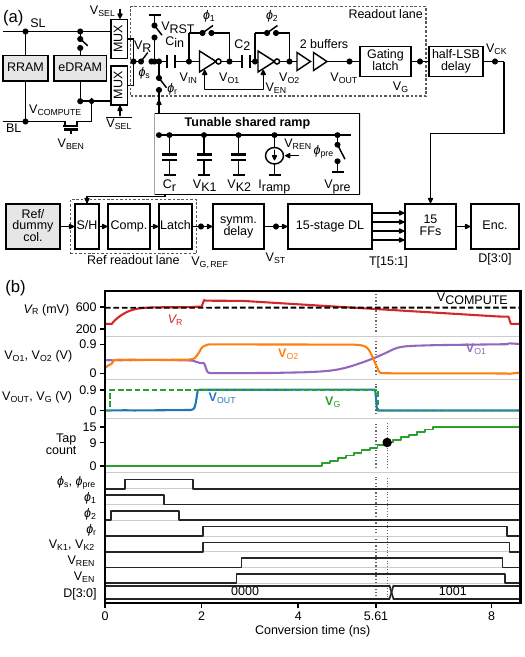}
\caption{Shared single-slope time-domain sensing. (a) Readout lane, ramp generator, and reference-triggered TDC. (b) Simulated conversion waveform for the ChainCIM readout.}
\label{vtc}
\end{figure}

\begin{figure}[t]
\centering
\includegraphics[width=\columnwidth]{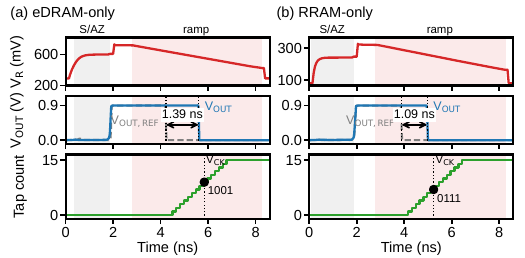}
\caption{Simulated waveforms of the shared time-domain readout under (a) eDRAM-only CIM and (b) RRAM-only CIM operation.}
\label{mc}
\end{figure}

\autoref{hdformer overview}(a) shows the ChainCIM macro, a fused analog CIM macro in which a multilevel RRAM array and an eDRAM array share source-line (SL) and bit-line (BL) connections through analog switches. Prior eDRAM and RRAM CIM macros have demonstrated charge-domain and multilevel MAC operations~\cite{10310140,10505723,9689060,9755965}, each within a single memory technology. The CENTAUR chip~\cite{11349414} integrates both RRAM and eDRAM macros in silicon for digital floating-point MAC: RRAM holds the static weight mantissas, whereas eDRAM holds the input-dependent exponent terms of the same MAC. Both prior approaches compute each matrix operation independently, so the output of one matrix operation does not become the stored operand of the next inside the macro. In contrast, the two technologies here form a fused pipeline. The RRAM array executes the first matrix operation of a chain, and its result is transferred to the eDRAM array through charge sharing on the shared lines and stored as the eDRAM cell states. The eDRAM array then executes the next operation directly on this stored intermediate. As a result, the intermediate remains inside the macro without conversion to the digital domain between the two stages.

Around the two arrays, the macro provides (1) a digital-to-analog converter (DAC) path that feeds the input operand into the RRAM array, (2) a digital-to-time converter (DTC) path that feeds the last operand bit-serially into the eDRAM array, and (3) input masking that supports the selective operations required by vector-quantized attention. For the transposable chain mode, the architecture additionally provides a transposed input path, and a transpose multiplexer (MUX) that readout the eDRAM result. Both arrays are read by a single sensing path consisting of a voltage-to-time converter (VTC), implemented as a single-slope auto-zero comparator, and a time-to-digital converter (TDC), which accommodates their different output-voltage ranges (\autoref{sec:circuit}). Finally, input and output buffers, an adder tree, and post-processing logic connect the macro to a global buffer and off-chip DRAM.

As shown in \autoref{hdformer overview}(b) and (c), the macro supports three operating modes. The chain mode executes a matrix chain whose intermediate passes to the next stage without transposition, whereas the transposable chain mode executes a chain whose intermediate must be transposed. In addition, the normal mode executes conventional GEMM on either array alone.

In the chain mode, computation proceeds in two phases. In phase~1, the input operand is applied through the DAC of the RRAM array and processed via resistance-controlled charge sharing, using a DC-current-free computation scheme similar to that in \cite{9731715}. The SL switches are then turned on while the BL switches, controlled by $V_{\mathrm{BEN}}$ in \autoref{vtc}(a), remain off, allowing the BL voltages to bias the RRAM cells at the desired operating point and the accumulated SL voltages to program the eDRAM cell states. In phase~2, the BLs are recharged before the BL
switches are turned on. The last operand ($C_{t}$) is then fed bit-serially into the eDRAM array and computed against the stored intermediate. The transposable chain mode follows the same BL switching sequence as the chain mode. The eDRAM array is first programmed through the RRAM array as in phase~1 of the chain mode. The input is then applied through the transposed DTC path, and the eDRAM array computes in the transposed direction leveraging the intrinsic transposability of its cells, as shown in \autoref{hdformer overview}(c). Once the results are accumulated on the eDRAM WL, the transpose MUX and the switches transfer them to the TDC for readout. In the normal mode, shown on the right of \autoref{hdformer overview}(b), the eDRAM array is programmed through the RRAM charge-sharing process, and the two arrays can operate as two conventional single-technology CIM arrays. Across all modes, computation is DC-current-free and proceeds through voltage-domain charge sharing, with the results sensed in the time domain by the TDC described in \autoref{sec:circuit}.

In the normal mode, the macro adopts the RRAM-assisted multilevel eDRAM programming scheme in~\cite{11026966} to write the eDRAM states through the RRAM array. Specifically, to initiate eDRAM-based computation, the RRAM program region ($W_{PROGRAM}$ in \autoref{hdformer overview}(a)) is first programmed with a fixed pattern of 16 consecutive '1's. For arbitrary 4-bit data writes, 64 rows of the RRAM array then encode the weighted bits from 1 to 8. This weighted-bit encoding eliminates the need for a high-precision analog input.

\subsection{Circuit Design and Implementation}
\label{sec:circuit}

\begin{figure}[t]
\centerline{\includegraphics[width=.5\linewidth]{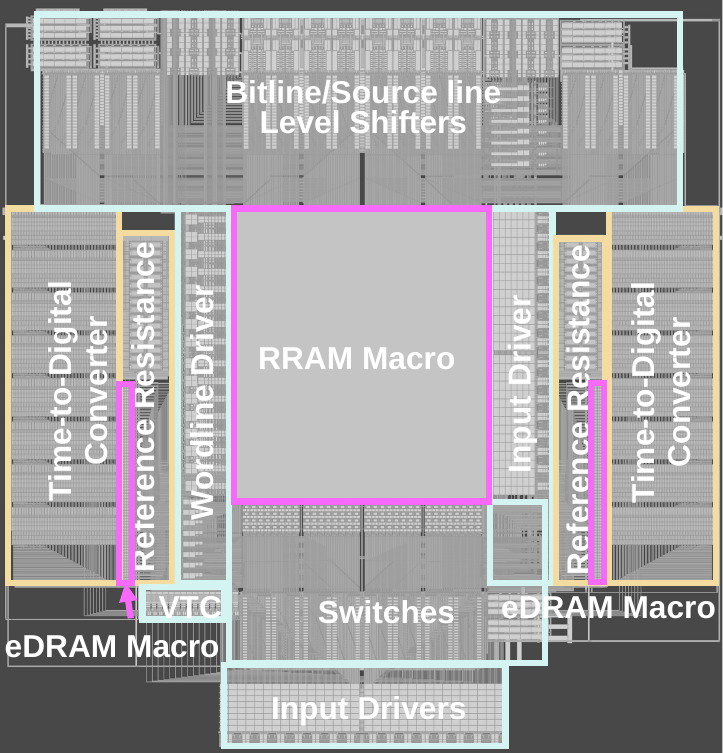}}
\caption{Layout of the ChainCIM macro in a 40-nm process.}
\label{layout}
\end{figure}

At the circuit level, the two arrays are coupled through the cell pair shown in \autoref{kernel}. Since the intermediate result is transferred through charge sharing, the storage-node (SN) precision can be decoupled from the RRAM cell precision. In the multi-bit configuration (\autoref{kernel}(a)), the RRAM array accumulates 4-bit by 2-bit products and transfers the analog intermediate to the analog SN, followed by bit-serial computation. Alternatively, for workloads with binary intermediates, a 1-bit SN configuration with 4-bit pulse-width-modulated (PWM) readout reduces the number of write and read cycles, as illustrated in \autoref{kernel}(b). Here, $C_B$ = 0.3~fF couples the SN to the BOOST line, while $C_G$ = 1.7~fF couples it to ground. For SN=1, the simulated discharge scales nearly linearly with the PWM input, reaching 21.1, 42.2, and 63.2~mV at input codes of 5, 10, and 15, respectively, whereas SN=0 exhibits a residual discharge of 11.3~mV. While this 1-bit configuration trades intermediate precision and output voltage swing for higher computation speed, we use the multi-bit configuration throughout circuit and system evaluation. Logical INT4/INT8 operands are mapped to the physical array precision through bit slicing and shift-and-add. Specifically, a 4-bit weight occupies two 2-bit RRAM cells in two columns, which are read out separately and combined digitally.

Across operating modes, the eDRAM array is programmed
through the RRAM charge-sharing process. Calibration during charge sharing is difficult, and RRAM CIM accuracy is strongly affected by device variation, IR drop, off-state current, and the sensing reference design~\cite{9755965,9689060,10336865}. In the fused modes, the SL voltage that programs the eDRAM results from charge sharing between the BL and SL of the RRAM array, which averages the two voltages and can attenuate input-voltage noise.

Fused execution removes the explicit conversion of intermediates between the two CIM stages, but the final outputs of both arrays must still be read out. At the same time, the RRAM and eDRAM arrays operate with different output-voltage ranges. Therefore, a conventional fixed-range voltage-domain analog-to-digital converter (ADC) would require either separate sensing paths or additional level conversion, which would partially offset the energy and area benefits of the fused architecture. To provide a single low-overhead readout interface for both memory domains, we use a single-slope VTC with an auto-zero comparator and two selectable initial ramp voltages followed by time-domain quantization with a TDC, as shown in \autoref{td sense}.

This time-domain readout is shared by the RRAM and eDRAM arrays. Each group of 16 data columns and one reference or dummy column is multiplexed onto 17 sensing lanes. On the eDRAM side, the row drivers are segmented in groups of 32 columns, each with a 4-bit input register, and a replica column trims the pulse width $T_u$ used for bit-serial inputs. During readout, each lane converts its sampled column voltage into a comparator edge. The reference edge launches a transition along a shared delay line, and each data lane uses its own comparator edge to sample the delay-line taps. The encoder then maps the sampled tap pattern to a code that represents the time interval between the two edges. 

The shared sensing circuit uses a column MUX controlled by $V_{\mathrm{SEL}}$ to select either the RRAM SL or the eDRAM $V_{\mathrm{COMPUTE}}$, with two initial ramp voltages accommodating their different voltage ranges, as shown in \autoref{vtc}(a). During sample-and-hold (S/H), $\phi_s$ controls voltage sampling through $C_{\mathrm{in}}$, while $\phi_1$ and $\phi_2$ control the auto-zero (AZ) operation of the two inverter stages, whose outputs are $V_{\mathrm{O1}}$ and $V_{\mathrm{O2}}$, respectively. Meanwhile, the shared ramp is precharged by $\phi_{\mathrm{pre}}$ and connected to the left plate of $C_{\mathrm{in}}$ by $\phi_r$. RRAM readout activates $V_{\mathrm{K1}}$, whereas eDRAM readout activates both $V_{\mathrm{K1}}$ and $V_{\mathrm{K2}}$. Supply gating for the two auto-zeroed inverter stages is controlled by $V_{\mathrm{EN}}$, and $V_{\mathrm{REN}}$ enables the constant-current ramp discharge. As illustrated in \autoref{vtc}(b), the ramp voltage $V_R$ decreases until the comparator switches, where $V_{\mathrm{OUT}}$ and $V_G$ denote the comparator and gating-latch outputs, respectively. The reference-lane edge $V_{\mathrm{ST}}$ then launches the 15-stage delay line (DL). Its taps are sampled by 15 flip-flops (FFs) clocked by $V_{\mathrm{CK}}$, which is generated by delaying $V_G$ by half a temporal least significant bit (LSB). Finally, the encoder (Enc.) converts the sampled tap states T[15:1] into the 4-bit output D[3:0]. 

The shared sensing path supports both eDRAM-only and RRAM-only CIM operations, as shown in \autoref{mc}, where S/AZ denotes the sampling and auto-zero phase. As in fused operation, the eDRAM-only readout samples $V_{\mathrm{COMPUTE}}$, whereas the RRAM-only readout samples the SL directly. The resulting time intervals between the comparator edges $V_{\mathrm{OUT,REF}}$ and $V_{\mathrm{OUT}}$ are 1.39 and 1.09~ns and yield output codes of 9 and 7, respectively, confirming the applicability of the shared sensing scheme to both CIM operations.

We evaluate the effective number of bits (ENOB) of the fused analog chain before TDC quantization using Monte Carlo simulation. Specifically, eDRAM read-transistor offsets produce an input-dependent error because each row offset $o_r$ is weighted by the corresponding input $x_r$. Digital correction subtracts $\sum_r x_r o_r$, raising the ENOB from 1.61 to 2.62 bits. Per-column gain calibration further increases the ENOB to 2.89 bits. Finally, incorporating charge stacking between the RRAM and eDRAM stages provides an SN write gain of approximately 1.9, improving the ENOB to 4.54 bits.

\autoref{layout} shows the layout of the fused macro in a 40-nm process. The macro is simulated at 0.9~V and 200~MHz. It integrates a $256\times256$ 2T-2R RRAM array and a $4\times256$ eDRAM array, along with a 4-bit TDC and a 256-to-16 column MUX, among other peripheral circuits. The RRAM array uses 2-bit cells with bit slicing to represent 4-bit weights and supports 64-row parallel accumulation with eight groups of eight rows. The eDRAM array stores multi-bit analog intermediates and supports four-row parallel readout. The softmax unit consumes 1.65~mW at 1.1~V and
occupies 0.016~mm$^2$. These parameters are used for all system-level simulations in \autoref{sec:system-eval}.

\section{System-Level Evaluation}
\label{sec:system-eval}

\subsection{HD-ViT on ChainCIM}

In this section, we evaluate the system-level energy of HD-ViT and related matrix-chain workloads on ChainCIM. Three designs are compared throughout: (1) eDRAM-only CIM, (2) conventional (separate) RRAM--eDRAM CIM, where the intermediate of each matrix product is read out and transferred between the two arrays operating in normal mode, and (3) the proposed fused execution on ChainCIM. All three designs share the macro parameters given in \autoref{sec:circuit} and use direct intermediate transfer under the adopted operand mappings.

\begin{figure}[t]
\centering
\includegraphics[width=.9\columnwidth]{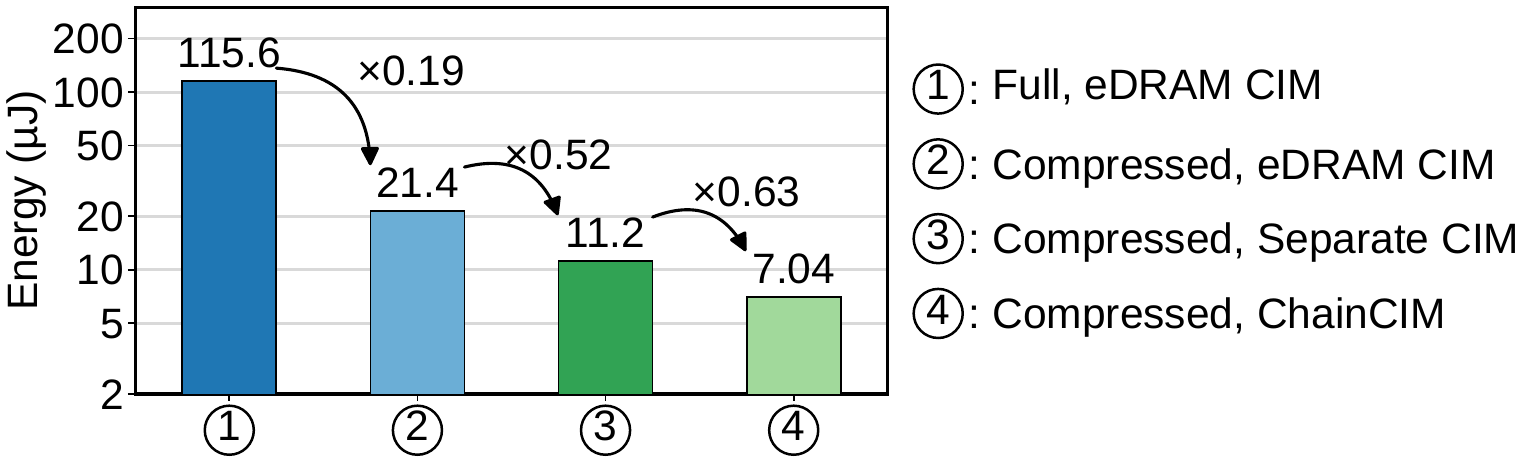}
\caption{Energy comparison over the compressed scope of HD-ViT across algorithmic compression and CIM architectures.}
\label{linear}
\end{figure}

We first examine the energy consumption of the HD-ViT components targeted by joint compression, including the MLP and attention layers in Blocks 8--11 and the HRR side memory (\autoref{linear}). Starting from 115.6~$\mu$J for the uncompressed model on eDRAM-only CIM, joint compression provides a $5.4\times$ reduction by lowering matrix operations and attention complexity. Next, mapping static operands to RRAM and dynamic operands to eDRAM yields a further $1.9\times$ reduction. Fused execution on ChainCIM then eliminates intermediate readout and transfer in the Kronecker chains and radix-8 DFT stages, which lowers the energy by another $1.6\times$ to 7.04~$\mu$J. Collectively, these three optimizations reduce the energy over this scope by $16.4\times$.

\begin{figure}[t]
\centering
\includegraphics[width=.9\columnwidth]{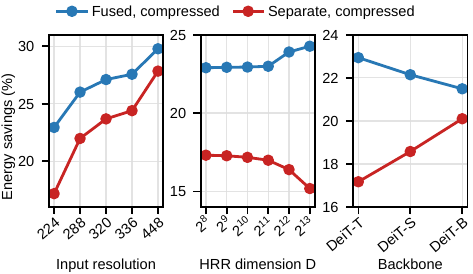}
\caption{Energy savings of HD-ViT on ChainCIM across input resolution, HRR dimension, and backbone size, normalized to the INT8 full model baseline on a conventional, separate RRAM--eDRAM CIM design in 40\,nm.}
\label{fig:benchmark}
\end{figure}

We next evaluate the full HD-ViT model, as shown in \autoref{fig:benchmark}. To isolate the scaling factors, we use a fixed representative operator configuration rather than the dataset-specific configurations selected by the validation-guided search in \autoref{sec:matrix-compression}. Specifically, this configuration applies Kronecker factorization with $k=4$, vector-quantized attention in all four adapted transformer blocks, 4-bit weights and 4-bit activations for the Kronecker path, and INT8 for the remaining quantized operators. At the default design point (DeiT-T, 224$\times$224 input, 16$\times$16 patches, 197 tokens including the class token, and HRR dimension $D=1024$), this compression reduces computation from 1.257 to 1.019~GMAC and the number of softmax elements from 1.397M to 0.931M, which lowers energy by 17.18\% relative to the full model and separate RRAM--eDRAM design. Applying fused execution to the same compressed model provides an additional 6.95\% energy reduction by eliminating 2.441~MiB of inter-CIM data movement. Collectively, the algorithm and hardware optimizations reduce the total energy by 22.94\% relative to the full model and separate RRAM--eDRAM design. 

The fused compressed design consistently achieves greater energy savings than separate execution across the sweep in \autoref{fig:benchmark}. While the benefit of fusion decreases with input resolution and backbone size, it increases with the HRR dimension.

\subsection{Generalization to Other Models}
\begin{table}[t]
\renewcommand{\arraystretch}{1.3}
\centering
\caption{Energy ($\mu$J) of circulant (CirCNN), VQ-attention (Transformer-VQ), and Kronecker-decomposed networks on eDRAM-only, separate, and fused CIM (ChainCIM)}
\label{table6}
\resizebox{\columnwidth}{!}{
\begin{threeparttable}
\begin{tabular}{|c|c|c|c|c|}
\hline
\multicolumn{5}{|c|}{Energy comparison among different networks\tnote{1}} \\
\Xhline{1.5pt}
\multicolumn{1}{|c|}{} & \multicolumn{2}{c|}{\makecell{\rule{0pt}{2.5ex}eDRAM-only\\ CIM}} & \multicolumn{2}{c|}{\makecell{\rule{0pt}{2.5ex}RRAM--eDRAM\\CIM}} \\
\cline{2-5}
\multicolumn{1}{|c|}{} & w/o Algo. Opt & w/ Algo. Opt & Separate & Fused \\
\Xhline{1.5pt}
CirCNN~\cite{Ding_2017} & 464.3 & 123.6 & 103.9 & \textbf{65.6} \\
\hline
Transformer-VQ & 1037.8 (30.0) & 562.8 (28.4) & 77.8 (3.3) & \textbf{77.8 (3.3)} \\
\hline
ResNet-18 (Kron-decomposed) & 464.3 & 95.0 & 38.0& \textbf{18.2} \\
\hline
ViT-T (Kron-decomposed) & 88.0 & 17.3 & 10.2 & \textbf{8.6} \\
\hline
\end{tabular}
\begin{tablenotes}
\footnotesize
\item[1] Transformer-VQ uses 577 tokens (17 in parentheses). Batch size is 1. 

Chains fall back to separate execution if fusion offers no energy savings.
\end{tablenotes}
\end{threeparttable}
}
\vspace{10pt}
\centering
\caption{Energy efficiency (TOPS/W) of the networks and CIM designs in \autoref{table6}}
\label{mylabel}
\resizebox{\columnwidth}{!}{
\begin{threeparttable}
\begin{tabular}{|c|c|c|c|c|}
\hline
\multicolumn{5}{|c|}{Energy efficiency comparison among different networks\tnote{1}} \\
\Xhline{1.5pt}
\multicolumn{1}{|c|}{} & \multicolumn{2}{c|}{\makecell{\rule{0pt}{2.5ex} eDRAM-only \\ CIM}} & \multicolumn{2}{c|}{\makecell{\rule{0pt}{2.5ex}RRAM--eDRAM\\CIM}} \\
\cline{2-5}
\multicolumn{1}{|c|}{} & w/o Algo. Opt & w/ Algo. Opt & Separate & Fused \\
\Xhline{1.5pt}
CirCNN~\cite{Ding_2017} & 5.10 & 5.28 & 6.27 & \textbf{9.94} \\
\hline
Transformer-VQ\cite{lingle2024transformervqlineartimetransformersvector} & 4.75 (3.37) & 5.23 (3.54) & 37.83 (30.98) & \textbf{37.83 (30.98)} \\
\hline
ResNet-18 (Kron-decomposed)\cite{hameed2022convolutionalneuralnetworkcompression} & 5.10 & 6.30 & 15.75 & \textbf{32.92} \\
\hline
ViT-T (Kron-decomposed) & 4.57 & 5.43 & 9.26 & \textbf{10.94} \\
\hline
\end{tabular}
\begin{tablenotes}
\footnotesize
\item[1] Transformer-VQ uses 577 tokens (17 in parentheses). Batch size is 1. 

Chains fall back to separate execution if fusion offers no energy savings.
\end{tablenotes}
\end{threeparttable}
}
\end{table}
The three rewrites introduced in \autoref{sec:matrix-compression} are not specific to HD-ViT. To evaluate how ChainCIM generalizes to other models, we compare total energy and energy efficiency across four representative workloads in \autoref{table6} and \autoref{mylabel}. These workloads cover (1) CirCNN for circulant (DFT) layers, (2) Transformer-VQ for VQ attention, and (3) Kronecker-decomposed ResNet-18 and ViT-T for Kronecker factorization. CirCNN and ResNet-18 process 256 $\times$ 256 images, whereas ViT-T takes 64 $\times$ 64 images with 8$\times$8 patches to produce 65 tokens including the class token. Transformer-VQ uses 16$\times$16 patches and is evaluated at both 384$\times$384 and 64$\times$64 input resolutions, yielding 577 and 17 tokens when the class token is included. Across these networks, the efficiency gains depend strongly on operator structure. Kronecker factorization alone reduces eDRAM-only CIM energy by $4.9\times$ on ResNet-18 and $5.1\times$ on ViT-T. Mapping the factorized networks onto separate RRAM--eDRAM CIM further reduces energy by $2.5\times$ and $1.7\times$, and fused execution on ChainCIM provides another $2.09\times$ and $1.2\times$ reduction, respectively. Overall, energy is reduced by $25.5\times$ for ResNet-18 and $10.2\times$ for ViT-T relative to the original networks on eDRAM-only CIM.

For CirCNN, the DFT rewrite reduces energy by $3.8\times$, and fused execution provides a further $1.6\times$ reduction over separate CIM. In contrast, for Transformer-VQ, the gains come from the VQ rewrite and from the RRAM--eDRAM mapping. At 577 tokens, VQ attention reduces energy by $1.8\times$ and the RRAM--eDRAM mapping lowers it by another $7.2\times$, which yields a $13.3\times$ overall reduction. Collectively, these results show that all three rewrites benefit from the RRAM--eDRAM CIM design, while fused execution is most effective when structured decomposition leads to matrix chains with reusable intermediates, as in the Kronecker and circulant networks. In such networks, fusion provides an additional $1.2\times$ to $2.09\times$ energy savings over the separate RRAM--eDRAM design.

\section{Conclusion}
\label{sec:conclusion}

In this work, we present HD-ViT and ChainCIM, a new neuro-symbolic vision model and a new fused RRAM--eDRAM CIM architecture co-designed around matrix-chain execution. From the algorithm perspective, the hierarchical HRR side memory in HD-ViT binds features from several backbone depths into a single class prototype, which improves few-shot class-incremental accuracy over final-layer heads. Joint compression and reformulation of the neural and symbolic components further convert DFT/iDFT binding, Kronecker-factorized layers, and vector-quantized attention into matrix chains. From the hardware perspective, the key insight of ChainCIM is to treat a matrix chain, rather than an isolated matrix multiplication, as the unit of in-memory execution, which removes the readout and conversion overheads between stages. System-level evaluation shows that these algorithm and hardware gains compound into an order-of-magnitude energy reduction. Together, HD-ViT and ChainCIM establish the matrix-chain pattern as a viable interface and knob between neuro-symbolic model design and CIM circuit and system design for efficient edge AI workloads.

\bibliographystyle{IEEEtran}
\bibliography{ref}

\end{document}